# Ultrafast laser-interface interaction as a mechanism of laser-induced damage and ablation of optical multilayers

**VITALY GRUZDEV[1,*], KIRILL BARANOV[1], AND DARYA KOKOVINA[1]**

*[1] Research and Education Center of Optics and Optical IT, ITMO University, St. Petersburg, Russia*
*V.G. contributed to the concept of this manuscript, ionization modeling, and theoretical estimations. K. B. contributed to data collection, parameter estimations, and simulations preparation, D. K. contributed to electromagnetic simulations and data preparation for ionization modeling. All authors equally contributed to manuscript preparation.*
**gruzdevvitaly@hotmail.com*

**Laser-induced damage (LID) in multilayer optical coatings remains a primary bottleneck for ultrafast high-power laser systems. Although LID is traditionally attributed to isolated defects, anomalously high damage thresholds of rugate filters and formation of flat-bottom pits challenge this paradigm, suggesting that laser-interface interactions play a crucial role in LID initiation. We show that free-carrier generation, electron diffusion, charge separation, local electric-field buildup, and the Franz-Keldysh effect at a coating interface collectively transform the pristine interface into an absorbing layer few nanometers thick. This mechanism offers a novel framework to advance simulations, coating-design strategy, and deposition techniques to improve LID resistance.**

Increase of output power of ultrafast laser systems is crucial for advancing diverse applications and technologies ranging from laser ignition of thermonuclear fusion and desk-top particle accelerators [1, 2] to high-rate ultrafast laser ablation for precise manufacturing [3]. A major bottleneck in scaling output-power is laser-induced damage (LID) of optical components [2, 4], i. e., irreversible modification of their optical properties by laser radiation. It is characterized by a fluence or intensity threshold that separates LID from normal propagation [4]. Among all laser optical components, multilayer optical coatings typically exhibit the lowest LID thresholds [2, 5], ultimately limiting the maximum power of ultrafast laser systems. Advancement of high-power ultrafast lasers critically depends on progress in understanding ultrafast LID in optical coatings [2] making it a primary focus of the field's research agenda.

Following extended studies of LID by longer laser pulses [4], the traditional paradigm of ultrafast LID attributes damage initiation to various micro- and nano-scale defects within the coatings [5]. It is well established [5, 6] that interfaces between coating layers tend to accommodate a higher density of defects that enhances light absorption and increases LID probability exactly at the interfaces. This concept is further supported by the fact that reflections and interference produce intensity peaks precisely at the interfaces in quarter-wave multilayer stacks [5] (Fig. 1A). To mitigate these issues and improve LID resistance, coating designs have been modified by incorporating protective or buried layers to shift these intensity peaks away from the interfaces or reduce their magnitude (Fig. 1B) [5]. Alongside these design refinements, significant advancements in coating fabrication have produced high-quality multilayers with reduced defect density and improved microstructure [5-7], yielding LID thresholds around 1 $J/cm^2$ [7]. Nevertheless, this progress has not entirely resolved the damage problem: the LID thresholds of these advanced coatings remain significantly lower than those of bulk materials and high-quality surfaces [5,7].

Addressing the LID issues paired with a search for advanced coating designs have yielded several groups of experimental results defy clear interpretation within the paradigm of defect-seeded LID. One notable case is the anomalous behavior of rugate coatings [5, 8-10]. Due to specialized deposition techniques, these coatings transition gradually from one material to another, resulting in cosine-shaped refractive index profiles rather than discrete interfaces. The frequently detected increase in absorption of the coatings [8-10] is typically attributed to the higher defect density inherent in mixing two materials during fabrication. Consequently, rugate coatings were expected to exhibit significantly lower LID thresholds than their discrete-interface counterparts.. However, $TiO_2/SiO_2$ rugate high reflectors fabricated at the Laser Zentrum Hannover (LZH) [8, 10] demonstrated LID thresholds nearly an order of magnitude higher for nanosecond laser pulses at 1064 nm. Subsequent attempts to replicate this finding resulted in either only marginal increases [9] or even reductions in LID thresholds [5] compared to similar sharp-interface coatings. The fact that increased absorption and defect density did not inevitably lower LID thresholds has fundamentally challenged the conventional concept of defect-initiated laser damage, driving the development of interface-free coatings, such as nanolaminates [11].

Other experimental studies have examined the formation of flat-bottom damage pits in coatings, caused by the blistering and delamination of the uppermost layers [5, 12-16]. It is a typical LID morphology observed with both nanosecond (ns) [12, 13] and femtosecond (fs) [14-16] laser pulses when fluences exceed the LID threshold by approximately 10–50%. For ns pulses, a representative flat-bottom pit — typically 10–30 μm in diameter and 2–4 layers deep [5, 13] - often features a central spot of enhanced damage spanning several hundred nanometers [5, 12, 13]. This feature is attributed to a nanoscale absorbing interfacial defect. The traditional LID paradigm [5, 13] suggests that laser radiation heats this defect, converting it into plasma that subsequently blisters and delaminates the coating layers above. This interpretation is supported by the close fit between the laser energy absorbed by the defect and the energy required to delaminate the top layers over a micrometer-scale area [13]. For example, Ref. [12] reports flat-bottom pits in a $SiO_2/HfO_2$ high-reflector produced by a single 3-ns laser pulse at a fluence of 15.2 $J/cm^2$. The removal of four top layers resulted in a flat-bottom pit with a 4.7 μm radius and a tiny (680 nm diameter) central spot of enhanced damage (Fig. 2 of Ref. [12]). Assuming a defect diameter of 680 nm and an absorption rate of approximately 10% (equivalent to the absorption of 10 nm of gold without plasmonic contribution), the total absorbed radiation energy is roughly 5.5 nJ. This energy is consumed to heat the layers adjacent to the defect to at least the $HfO_2$ fracturing temperature (about $550^{o}C$ [17]), generate thermal stresses and cause the deformation, disruption, and delamination of the 4 layers above the defect. The minimum energy required for these processes — assuming zero losses and no leakage — is 3.66 nJ. This value aligns closely with the total absorbed laser energy, thereby supporting the hypothesis of defect-initiated delamination [13].

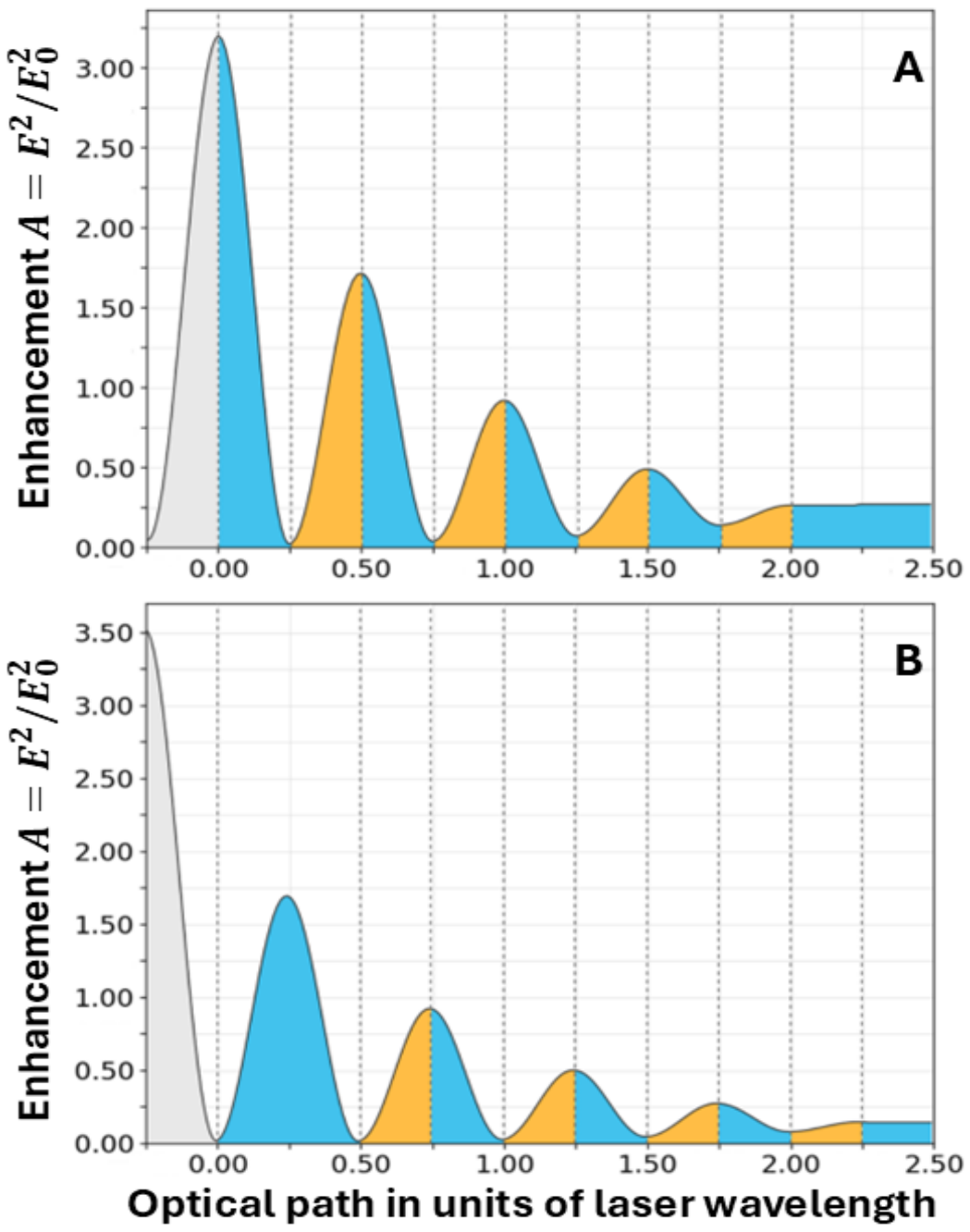

Fig. 1. Squared peak electric-field in (a) a regular $\lambda/4$ high reflector made of 8 $SiO_2/HfO_2$ layer pairs and (b) the same high reflector with protective $\lambda/2$ $SiO_2$ layer on $SiO_2$ substrate. Blue areas - $SiO_2$, orange areas - $HfO_2$, grey – air. Light incidence is from the left.

However, this does not apply to flat-bottom pits produced by fs laser pulses. A key characteristic of these pits is the absence of detectable severe-damage spots [14-16] that could be attributed to interfacial defects Estimates consistent with the previous discussion indicate that the total laser-pulse energy absorbed by a defect with a 680-nm diameter is approximately 0.8 nJ at a laser fluence of 2.5 $J/cm^2$ [16]. However, the total energy required for stress generation, two-layer deformation, disruption, and delamination exceeds 3 nJ. Consequently, the model of flat-bottom pits initiated by an isolated interfacial defect fails to explain how the energy necessary for pit formation is absorbed by the coatings and subsequently distributed uniformly across the laser spot.

Therefore, the data on LID of rugate coatings and formation of μm-scale flat-bottom pits cannot be adequately explained in terms of the defect-seeded LID paradigm. Since both phenomena demonstrate weak correlation with presence of isolated defects, high-power laser-interface interactions must be re-evaluated to identify mechanisms driving homogeneous micrometer-scale absorption.

We report a mechanism for initiating slightly-above-threshold LID and ablation of coatings driven by free-carrier generation, electron diffusion, charge separation, electric-field buildup, and the Franz-Keldysh effect at a dielectric-dielectric interface that collectively transform the pristine interface into a nanometer-thick absorbing layer. This mechanism explains how energy is deposited into the coating to drive thermo-mechanical processes. It is based on the observation that nonlinear absorption and free-carrier generation rates differ by orders of magnitude in typical low-index versus high-index materials (Fig. 2) due to their significant band gap disparities..

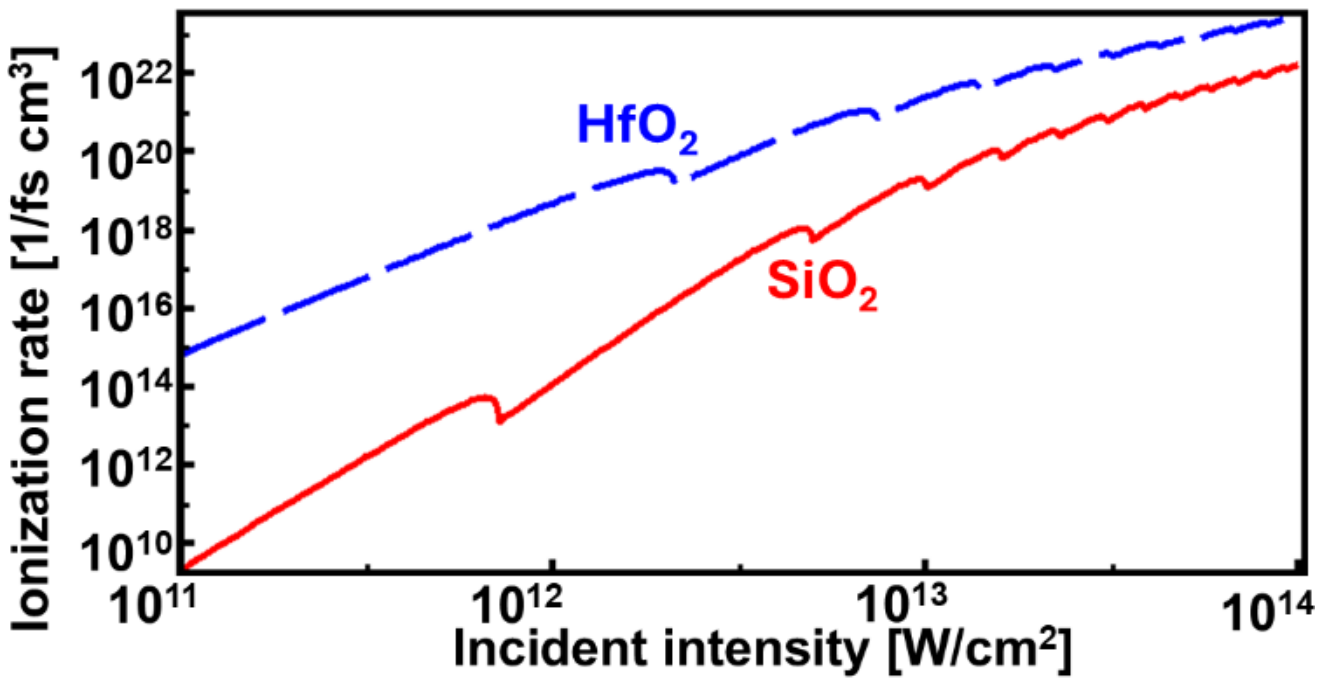

Fig. 2. Photoionization rate vs incident laser intensity evaluated by the Keldysh formula of Ref. [18] for parameters of silica (red solid) and hafnia (blue dashed) listed in Table 1.

Specifically, we consider the normal incidence of a 100-fs laser pulse onto a $SiO_2/HfO_2$ quarter-wave stack, as illustrated in Fig. 1A. The central wavelength is 800 nm, and the material parameters are summarized in Table 1. Based on experimental data [19] and simulations with the Boltzmann kinetic equation [20] we neglect the impact of impact ionization. Photoionization is simulated using the Keldysh formula [18] accounting for independent transitions from both heavy- and light-hole valence bands to the same conduction band. The electric-field amplitude used in the Keldysh formula is treated as the local field $E_L$:

$$E_L = \frac{3}{2+n^2} E_0, \tag{1}$$

calculated via the real part of refractive index $n$ and the field $E_0$ by the plane-wave formula applied to the highest intensity peak at the first interface (Fig. 1). LID thresholds by fs pulses correspond to intensity slightly above 10 $TW/cm^2$ [16], where the photoionization rates differ by 2 orders of magnitude (Fig. 2).

This difference creates the initial disruption of free-carrier density at the interface (Fig. 3, black dashed line). Given the negligible hole mobility and the specific hole transport in $SiO_2$ and $HfO_2$ [26, 27], we neglect the dynamics during the laser pulse and exclusively consider free electrons. By treating this as a 1D problem, we formulate scalar equations for the relevant vectors. Furthermore, we assume the free-electron population has reached quasi-equilibrium by the onset of the diffusion stage (it takes some 10 fs [20]) and can be described in terms of temperature.

**Table 1. Material parameters of Thin Films**

| Parameter | $SiO_2$ | $HfO_2$ |
| --- | --- | --- |
| Band gap [eV] | 9.0 [21] | 5.4 [24] |
| Effective electron mass $m_e/m_0$ | 0.48 [22] | 1.09 [23] |
| Effective heavy hole mass $m_h/m_0$ | 8.0 [22] | 8.3 [23] |
| Refractive index at 800 nm | 1.45 [21] | 1.98 [21] |
| Free-electron mobility $\mu_e$ [$cm^2/V·s$]] | 20.0 [25] | 2.0 [27] |
| Free-hole mobility $\mu_h$ [$cm^2/V·s$]] | 0.1 [26] | 0.1 [27] |

The electron-density disruption at the interface leads to intensive diffusion of free electrons from hafnia to silica, which current density:

$$j_{Df} = -qD_e \frac{\partial N}{\partial x}, \tag{2}$$

is evaluated via electron charge $q$, free-electron density $N$, and electron diffusion coefficient $D_e$. The latter is related to electron mobility $\mu_e$ and temperature $T_e$ by the Einstein equation:

$$D_e = \mu_e \frac{k_B T_e}{q}. \tag{3}$$

The diffusion transforms the disruption into a gradient of electron density across the interface (Fig. 3, green dotted line). As electrons diffuse, they leave behind immobile holes in the hafnia and create an excess positive charge on one side of the interface (layer C in Fig. 3). Conversely, the arriving free electrons create an excess negative charge in the fused silica on the opposite side (layer D in Fig. 3). This charge separation establishes a double-layer structure, functioning like a flat capacitor with a quasi-static electric field $E_{}_S$ concentrated exclusively between the charged layers. The field drives a drift current:

$$j_e = -qN\mu_e E_S, \tag{4}$$

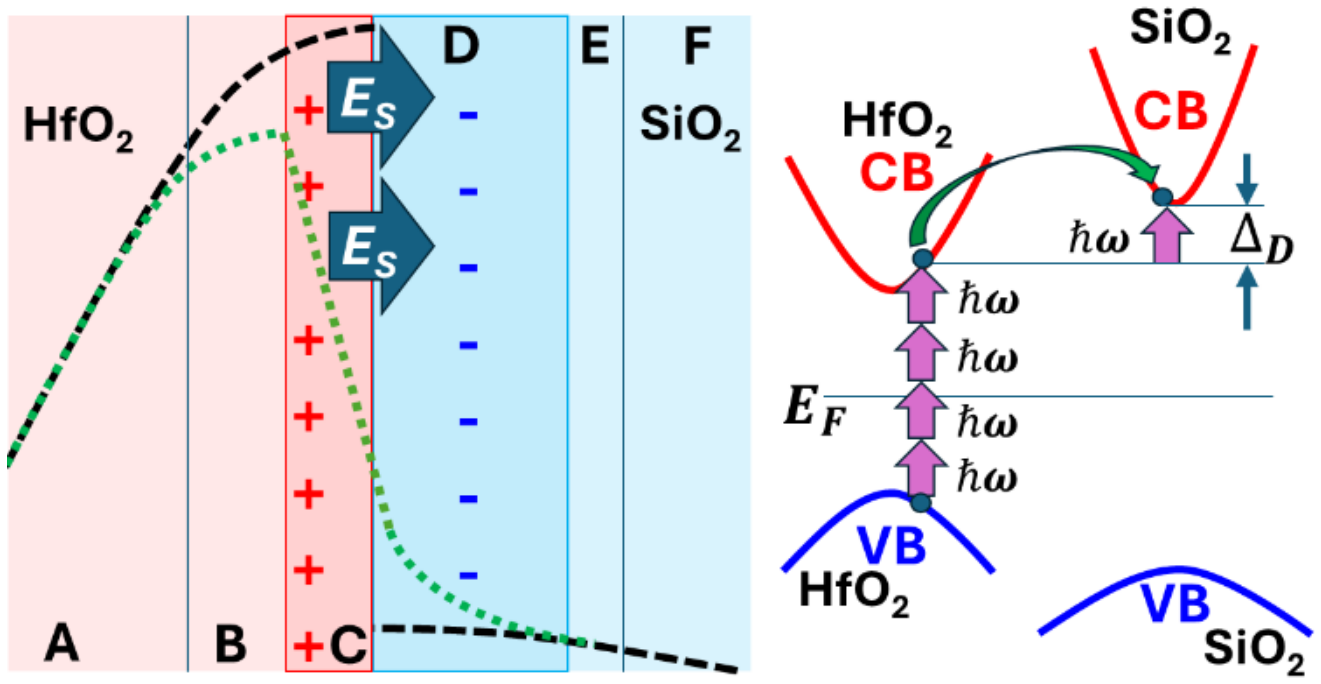

Fig. 3. Left side - a sketch of transformation of initial free-electron density (black dashed) generated at an interface between $HfO_2$ (pink) and $SiO_2$ (blue) into smoothed distribution (green dotted). Right side illustrates the potential barrier experienced by the electrons diffusing from $HfO_2$ to $SiO_2$. All notations are explained in the text.

which direction is opposite to the direction of diffusion flow of Eq. (2). A steady state is reached at the interface when the two currents compensate each other:

$$qD_e \frac{\partial N}{\partial x} = qN\mu_e E_S. \tag{5}$$

From Eq. (5), magnitude of the quasi-static field can be estimated:

$$E_S = \frac{\partial N}{\partial x} \cdot \frac{D_e}{N\mu_e}. \tag{6}$$

The electron-density gradient can be evaluated by use of effective separation $d$ of the two charged layers:

$$\frac{\partial N}{\partial x} \approx \frac{N_{HfO2} - N_{SiO2}}{d} \approx \frac{N_{HfO2}}{d}, \tag{7}$$

where we employ the fact that $N_{HfO2} \gg N_{SiO2}$. For estimation of the separation distance $d$, we note that it is given by the sum of diffusion lengths of silica $L_{Si}$ and hafnia $L_{Hf}$:

$$d \approx L_{Si} + L_{Hf} = \sqrt{D_{eSi} t_D} + \sqrt{D_{eHf} t_D}, \tag{8}$$

where $t_D$ is duration of the equilibration period ultimately limited by laser pulsewidth $\tau_P$. Temperature dependence of electron mobility and the Einstein relation of Eq. (3) imply that the diffusion length depends on the electron thermal energy $k_B T_e$ which can vary across a wide range. We estimate the lower limit of thermal energy at $k_B T_e \approx 0.3$ eV, corresponding to the excess energy of the lowest-order multiphoton transition over the $HfO_2$ band gap. The upper limit is estimated at $k_B T_e \approx 3$ eV, which matches the absorption of two additional photons required to satisfy the modified band gap of the Keldysh model (Fig. 2). Based on the data in Table 1, these estimates yield a separation distance $d$ ranging from 10 nm (for $k_B T_e \approx 0.3$ eV) to 33 nm (for $k_B T_e \approx 3$ eV). Due to the significant discrepancy between the electron mobilities of hafnia and silica, the diffusion length of silica is at least 3.2 times larger than that of hafnia. Furthermore, reported values for hafnia electron mobility as low as 1 $cm^2$/V s [28] can reduce the hafnia diffusion length to just a few nanometers making it 4.3 times smaller than that of silica. Consequently, the double-layer structure is asymmetric relative to the initial interface: the electron density gradient is primarily hosted by the hafnia layer, whereas the silica layer dominantly contributes to the drift current. Therefore, it is reasonable to use the silica mobility and electron density in the right-hand part of Eq. 5), and the diffusion coefficient and density gradient of hafnia in the left-hand part. Accordingly, Eq. (6) yields the field estimate:

$$E_S = \frac{N_{HfO2}}{N_{SiO2}} \cdot \frac{1}{d} \cdot \frac{k_B T_e}{q} \cdot \frac{\mu_{HfO2}}{\mu_{SiO2}}. \tag{9}$$

The first fractional factor of Eq. (9) can be estimated from the initial free-electron density generated by the photoionization. By substituting the minimum and maximum thermal energy values into Eq. (8) and Eq. (9), the quasi-static electric field is found to be in the range of 0.3 to 3 GV/m. This field is mainly concentrated within the regions C and D of the double-layer near-interface structure (Fig. 3) with minor extension to the adjacent areas B and E. According to simple electrostatic theory for parallel-plate capacitors, this quasi-static field does not affect materials significantly beyond the double-layer structure, namely in areas A and F (Fig. 3). The magnitude of this field is sufficient to induce band-gap modification near the interface via the Franz-Keldysh effect [29]. The magnitude of the band-gap modification can be estimated as follows [29]:

$$\delta\Delta \sim \left[\frac{(q\hbar E_S)^2}{2m}\right]^{1/3}, \tag{10}$$

where $m$ is reduced effective electron-hole mass of either silica or hafnia. At quasi-static fields of GV/m, the bandgap modification reaches a few eV. Consequently, such fields can reduce the hafnia bandgap to the energy of a single laser photon and transform the double-charged layer into a perfectly absorbing layer. While the threshold laser intensity required to shrink the hafnia bandgap exactly to the single-photon energy can be estimated by Eqs. (9) and (10), this estimation depends on how electron temperature and free-electron density scale with laser intensity. For example, assuming (a) linear laser-intensity scaling of free-electron temperature $T_e = \beta I$ according to the Drude model; (b) power-law scaling for multiphoton ionization rates in hafnia and silica $w_{Hf} = \alpha_{Hf} I^K$ and $w_{Si} = \alpha_{Si} I^M$ respectively; and (c) a classical-gas model with the Boltzmann distribution of free electrons, the following scaling of the threshold intensity with laser-photon energy $\hbar\omega$ and pulsewidth $\tau_P$ is obtained:

$$I_{TH} = B\tau_P^{\frac{3}{8}-\frac{M-K}{2}} \left(\Delta_g - \hbar\omega\right)^{\frac{3}{8}-\frac{M-K}{2}}, \tag{11}$$

where $B$ combines all laser-independent material parameters.

Finally, we note that diffusing electrons encounter a potential barrier caused by the band-gap offset between silica and hafnia. Prior to laser action, the potential barrier height calculated from the Fermi energy $E_F$ is half of the band-gap difference (Fig. 3), i. e., 1.8 eV. However, a mismatch exists between the total energy of the minimum number of simultaneously absorbed laser photons (6 eV for 4 photons at 800 nm) and the hafnia band gap (5.4 eV). Consequently, electrons enter the conduction band with an excessive energy of 0.3 eV and face a reduced potential barrier of $\Delta_D \approx 1.5$ eV which aligns perfectly with the energy of laser photons. Since electron transfer over this barrier is assisted by one-photon absorption under these specific laser parameters, the influence of the barrier on diffusion can be neglected.

To summarize, we have proposed a model of ultrafast laser interaction with dielectric-dielectric interface that initiates LID and ablation. This process is driven by laser-induced ionization, free-carrier generation, electron diffusion, and charge separation, which collectively build up a quasi-static electric field normal to the interface. The estimated field strengths are sufficient to reduce band gaps by several eV through the Franz-Keldysh effect. Furthermore, estimates based on Fig. 2 and Table 1 suggest that fields in the GV/m range are generated at free-electron plasma densities well below the critical density for the given laser wavelength. Therefore, the LID threshold of this model is defined by the laser intensity required to shrink the high-index material's band gap to the single-photon energy thereby initiating one-photon absorption. The resulting highly absorbing layer is localized within a few nanometers of the high-index material. Increasing the laser intensity beyond the threshold expands the area of the enhanced-absorption spot, but maintains a constant one-photon laser-induced absorption rate within it. Consequently, this mechanism promotes the formation of damage spots with a homogeneous morphology similar to flat-bottom pits. Current LID simulation approaches overlook this effect because the typical coordinate increments they employ are 10 nm or larger (e. g., see Ref.[24]) that are insufficient to accurately capture the interface interactions. Reduction of coordinate increments to sub-nm range is required to correctly simulate the laser-interface interactions. Finally, Eq. (9) highlights a need for further analysis of the influence of material parameters on LID and ablation of optical multilayers and emphasizes the parameters neglected by the traditional LID models, e. g., electron mobility and diffusion coefficient.

**Disclosures.** The authors declare no conflicts of interest.

**Data availability.** No data were generated or analyzed in the presented research.

# FULL REFERENCES